\documentclass[aps,prb,twocolumn,superscriptaddress,amsmath,amssymb,longbibliography]{revtex4-2}
\usepackage[dvipdfmx]{graphicx}
\usepackage{bm}
\usepackage{dcolumn}
\usepackage{booktabs}
\usepackage{xcolor}
\usepackage{physics}

\begin{document}
\title{Remote-band geometry and dispersion in the Ginzburg--Landau coherence length of flat-band superconductors}
\author{Yasuhiro Tada}
\email{ytada@hiroshima-u.ac.jp}
\affiliation{Quantum Matter Program, Graduate School of Advanced Science and Engineering, Hiroshima University,
Higashihiroshima, Hiroshima 739-8530, Japan}
\affiliation{Institute for Solid State Physics, University of Tokyo, Kashiwa 277-8581, Japan}

\begin{abstract}
We study how remote bands modify the Ginzburg--Landau (GL) coherence length of an isolated flat-band superconductor within the ladder approximation.  For a spectrally flattened $N$-orbital model, we derive a simple closed relation showing that the full multiband GL coherence length is shorter than its band-projected value despite identical quantum geometry.  We then allow distinct dispersive remote bands and obtain the general weak-coupling correction under symmetry conditions.  The correction separates into a positive target--remote quantum-metric term and negative contributions from remote-band velocities and relative remote-band geometry, so its sign need not be universal.  Calculations for the honeycomb-lattice Li--Wu and square-lattice Kapit--Mueller models illustrate both shortening and lengthening of the GL coherence length.  These results clarify the limits of geometric estimates of the coherence length derived from band projection in multiband Gaussian GL theory.
\end{abstract}
\maketitle

\section{Introduction}
\label{sec:introduction}

Quantum geometry provides an important perspective on superconductivity in
narrow-band systems~\cite{PeottaTorma2015,Julku2016,Liang2017,Torma2018,Torma2022,Hu2019,Xie2020,Hofmann2020,Hofmann2023,Herrero2022,Huhtinen2022,Herzog2026,Chan2022,MiuraYanase2026}. 
In a conventional weak-coupling superconductor, the
coherence length is commonly associated with the Fermi velocity and the
pairing gap. Such a velocity-based estimate becomes less informative as
an electronic band approaches the flat-band limit. At the same time, the
Bloch wave functions retain a nontrivial momentum dependence, and the quantum
metric can contribute to the superfluid weight even when the band
velocity vanishes. It is therefore
natural to ask how quantum geometry enters the characteristic spatial
scales of flat-band superconductivity.

This question is also motivated by experiments on superconducting moiré systems, where superconductivity has been observed in twisted bilayer and multilayer graphene as well as twisted transition-metal dichalcogenides~\cite{Cao2018, Yankowitz2019, Lu2019, Park2021, Tian2023, Xia2025, Guo2025, Liu2026}. In a superconducting Dirac flat-band regime, a coherence length of about 55 nm was inferred from the perpendicular critical field~\cite{Tian2023}, whereas a velocity-based BCS estimate gives only about 2.6 nm in a theoretical comparison~\cite{ChenLaw2024}. 
More recently, electric-field dependent measurements of superconductivity in alternating-twist quadralayer graphene, combined with theoretical analysis, have suggested an important role of band hybridization and quantum geometry in the superconducting response~\cite{Liu2026}. 
These observations motivate a closer examination of how quantum geometry and multiband effects determine the characteristic length scales of flat-band superconductivity.

A band-projected microscopic Ginzburg–Landau (GL) theory contains a quantum-metric contribution to the gradient coefficient and provides a natural length scale for interpreting such measurements~\cite{ChenLaw2024}. A geometric contribution to the coherence length, including a lower-bound interpretation under specified assumptions, was subsequently investigated~\cite{HuChenLaw2025}.
The relation between quantum geometry and coherence length is, however, more subtle in a multiband description~\cite{Iskin2023,Iskin2024,Iskin2024_2,ThuminBouzerar2025,Iskin2025,EldenIskin2026,Li2025,Ozkurt2026,Kalkan2026,Kalkan2026_2,Chen2026,Lee2026}. A general microscopic GL formulation has shown that the gradient coefficient contains both intraband dispersive terms and interband geometric terms~\cite{Iskin2023}. In a dilute three-dimensional pyrochlore superconductor with touching flat and dispersive bands, it was found that the GL coherence length decreases strongly with increasing attraction, illustrating a regime in which a geometric length does not provide a universal lower bound~\cite{Iskin2024,Iskin2024_2}. Studies of other flat-band lattice systems have likewise demonstrated that different correlation lengths and Cooper-pair sizes need not coincide with each other or with a quantum-metric length~\cite{ThuminBouzerar2025,Iskin2025,EldenIskin2026,Li2025,Ozkurt2026,Kalkan2026,Chen2026,Lee2026}. These results raise a broader question of under what conditions the geometric length obtained from band projection provides a reliable description of the GL coherence length in a multiband system.

Addressing this question requires understanding how remote bands modify the Cooper pairing susceptibility beyond the isolated-band approximation. The GL coherence length is determined by the ratio of the momentum-gradient coefficient to the temperature derivative of the inverse Cooper pair susceptibility, and remote bands can affect both quantities. Their contributions depend not only on the energy separations from the target band but also on remote-band dispersions and interband quantum geometry. Although previous multiband analyses have identified geometric contributions and demonstrated substantial shortening in specific settings~\cite{Iskin2023,Iskin2024,Iskin2024_2}, the conditions under which remote bands shorten or enhance the GL coherence length remain to be clarified.

In this work, we investigate these conditions for an isolated, exactly flat target band, keeping its Bloch projector fixed while varying the remote-band spectrum. Within the ladder approximation, we first derive a simple relation between the full multiband and band-projected GL coherence lengths for a spectrally flattened model with a common remote-band energy. We then extend the analysis to distinct, dispersive remote bands and identify competing geometric and dispersive contributions to the leading weak-coupling correction. Calculations for the Li–Wu and Kapit–Mueller models~\cite{LiWu2026,KapitMueller2010} demonstrate how the remote-band spectrum controls both the magnitude and sign of the correction. We also examine the effects of a finite target-band width, distinguishing genuine multiband corrections from changes caused by the breakdown of the ideal flat-band limit.

\section{Analytical results for multiband flat-band models}
\label{sec:analytic}

Following the formulation of multiband GL theory~\cite{Iskin2023} and the geometric interpretation of the flat-band GL coherence  length~\cite{ChenLaw2024}, we first discuss the Cooper pairing susceptibility within the ladder approximation for a class of spectrally flattened Hamiltonians.  We then relax the condition of the model and distinguish the geometric and dispersive remote-band contributions to the leading weak-coupling correction.  Throughout, the quantum geometry of the target flat band is held fixed, so that variations of the full-band GL coherence length can be attributed to the remote spectrum.
Note that the ladder approximation provides 
a well-defined Gaussian description of the pairing instability in flat band systems~\cite{ChenLaw2024}, although the true finite-temperature transition is a Berezinskii-Kosterlitz-Thouless transition in a two-dimensional system.

\subsection{Model and Cooper susceptibility}
\label{sec:analytic_model}

We consider a lattice model with $N$ physical orbitals per unit cell and two spin components related by time reversal.  Let $P(\boldsymbol{k})$ be the rank-one projector onto an isolated Bloch band.  We choose the spin-up single-particle Hamiltonian to be
\begin{equation}
 h_\uparrow(\boldsymbol{k})
   =\Delta\bigl[1_N-P(\boldsymbol{k})\bigr],
 \qquad \Delta>0,
 \label{eq:flattened_h}
\end{equation}
and impose $h_\downarrow(-\boldsymbol{k})=h_\uparrow(\boldsymbol{k})^*$ in the orbital basis for which the time-reversal symmetry is preserved.  Thus the target band has energy $\varepsilon_0=0$, while all $N-1$ remote bands have energy $\varepsilon_1=\Delta$.  The target projector, its Chern number, and its quantum metric are independent of $\Delta$.  As in the original attractive Hubbard model, the interaction is local in the physical-orbital basis,
\begin{equation}
 H_{\mathrm{int}}=-U\sum_{\boldsymbol R,\alpha}
 n_{\boldsymbol R\alpha\uparrow}n_{\boldsymbol R\alpha\downarrow},
 \qquad U>0.
 \label{eq:interaction}
\end{equation}
Throughout this section the effective chemical potential is fixed at the target-band energy, $\mu=0$.

For the onsite pair fields $\hat\Delta_\alpha(\boldsymbol q)$
let $\Pi_{\alpha\beta}(\boldsymbol q,T)$ denote the static noninteracting Cooper pairing susceptibility at temperature $T$ (see Appendix~\ref{app:embedding} for details of the notation).  Defining $\boldsymbol{k}_\pm=\boldsymbol{k}\pm\boldsymbol q/2$ and $Q(\boldsymbol{k})=1_N-P(\boldsymbol{k})$, we write it as
\begin{align}
 \Pi_{\alpha\beta}(\boldsymbol q,T)
 &=\Big\langle\sum_{s,t=0,1}F_{st}(T)
 [P_s(\boldsymbol{k}_+)]_{\alpha\beta}[P_t(\boldsymbol{k}_-)]_{\beta\alpha}\Big\rangle_{\!\mathrm{BZ}},
 \label{eq:pair_bubble}\\
 P_0&=P,\qquad P_1=Q.\nonumber
\end{align}
where $\langle\cdots\rangle_{\mathrm{BZ}}$ is the normalized Brillouin-zone average.  The indices $s,t=1$ refer to the entire degenerate remote-band subspace, rather than to individual remote bands.  The usual thermal factors are
\begin{equation}
 F_{st}(T)=\frac{1-f(\varepsilon_s)-f(\varepsilon_t)}
 {\varepsilon_s+\varepsilon_t},
 \qquad f(E)=\frac{1}{e^{E/T}+1}.
 \label{eq:thermal_weights}
\end{equation}
Because the remote bands are degenerate and $\mu=0$, these factors reduce to just two distinct values:
\begin{align}
 F_{00}(T)&=\frac{1}{4T},\nonumber\\
 F_{01}(T)=F_{10}(T)=F_{11}(T)
 &\equiv F_\Delta(T)=\frac{\tanh(\Delta/2T)}{2\Delta}.
 \label{eq:two_weights}
\end{align}
Using $P+Q=1_N$ in Eq.~\eqref{eq:pair_bubble} gives the exact matrix identity
\begin{equation}
 \;
 \boldsymbol\Pi(\boldsymbol q,T)
 =F_\Delta(T)1_N
 +[F_{00}(T)-F_\Delta(T)]\,\boldsymbol M(\boldsymbol q),\;
 \label{eq:factorization}
\end{equation}
where
\begin{equation}
 M_{\alpha\beta}(\boldsymbol q)
 =\left\langle
 P_{\alpha\beta}(\boldsymbol{k}_+)
 P_{\beta\alpha}(\boldsymbol{k}_-)
 \right\rangle_{\!\mathrm{BZ}}.
 \label{eq:M_definition}
\end{equation}
Equation~\eqref{eq:factorization} is an algebraic consequence of spectral flattening and band completeness. 
It also shows that the wave-vector dependence of the full-band susceptibility is carried entirely by the projected-band matrix $\boldsymbol M(\boldsymbol q)$.

\subsection{The geometric scale of the projected pairing mode}
\label{sec:analytic_geometry}

We assume that the flat band consists of the $N$ orbitals with equal weights,
\begin{equation}
 \left\langle P_{\alpha\alpha}(\boldsymbol{k})\right\rangle_{\!\mathrm{BZ}}
 =\frac1N\qquad(\alpha=1,\ldots,N).
 \label{eq:uniform_weight}
\end{equation}
This is a natural assumption for various models such as LW and KM models discussed in Sec.~\ref{sec:applications} where the orbitals are physically equivalent under lattice symmetries.
At $\boldsymbol q=\boldsymbol0$, the matrix $\boldsymbol M$ has nonnegative entries $M_{\alpha\beta}(0)=\langle|P_{\alpha\beta}(\boldsymbol{k})|^2\rangle_{\mathrm{BZ}}$.  By $P^2=P$, its row sums obey
\begin{equation}
 \sum_\beta M_{\alpha\beta}(0)
 =\left\langle P_{\alpha\alpha}(\boldsymbol{k})\right\rangle_{\!\mathrm{BZ}}
 =\frac1N.
 \label{eq:row_sum}
\end{equation}
Consequently, the normalized uniform vector $|e\rangle=(1,\ldots,1)^\mathsf{T}/\sqrt N$ is an eigenvector with the largest eigenvalue $m(0)=1/N$.  We assume that this eigenvalue is nondegenerate and varies analytically around zero pair momentum.  Along a chosen direction $\hat{\boldsymbol e}_i$, we define the projected length $\ell_{\mathrm{proj},i}$ by
\begin{equation}
 m(q_i\hat{\boldsymbol e}_i)
 =\frac1N\bigl[1-\ell_{\mathrm{proj},i}^2q_i^2
 +O(q_i^4)\bigr],
 \label{eq:m_expansion}
\end{equation}
where $m(\boldsymbol q)$ denotes the largest eigenvalue of $\boldsymbol M(\boldsymbol q)$.  In the models considered below, the pairing response is isotropic and we write $\ell_{\mathrm{proj},i}=\ell_{\mathrm{proj}}$.

The connection to the Bloch quantum metric is immediate, but it requires a qualification.  For a rank-one projector we define
\begin{equation}
 g_{ij}(\boldsymbol{k})
 =\frac12\operatorname{tr}\bigl[
 (\partial_{k_i}P)(\partial_{k_j}P)\bigr],
 \qquad \bar g_{ij}=\langle g_{ij}(\boldsymbol{k})\rangle_{\mathrm{BZ}}.
 \label{eq:metric}
\end{equation}
The uniform-mode matrix element satisfies
\begin{align}
 \langle e|\boldsymbol M(\boldsymbol q)|e\rangle
 &=\frac1N\left\langle
 \operatorname{tr}\bigl[P(\boldsymbol{k}_+)P(\boldsymbol{k}_-)\bigr]
 \right\rangle_{\!\mathrm{BZ}}\nonumber\\
 &=\frac1N\bigl[1-\bar g_{ij}q_iq_j+O(q^4)\bigr].
 \label{eq:metric_overlap}
\end{align}
If the leading pairing eigenmode has no first-order mixing with other orbital pairing modes as $\boldsymbol q$ departs from zero, Eqs.~\eqref{eq:m_expansion} and \eqref{eq:metric_overlap} imply $\ell_{\mathrm{proj},i}^2=\bar g_{ii}$ (see Appendix~\ref{app:embedding} for details).  The latter equality is not assumed for arbitrary projectors, but it holds for the ideal Li--Wu and Kapit--Mueller models discussed in Sec.~III, for which $\ell_{\mathrm{proj}}=\ell_{\mathrm{geom}}\equiv\sqrt{\bar g_{xx}}=\sqrt{\bar g_{yy}}$.

If the remote bands are omitted altogether, the projected susceptibility is $\boldsymbol\Pi_{\mathrm{proj}}=F_{00}\boldsymbol M$, and the Thouless criterion~\cite{Thouless1960} within the ladder approximation gives
\begin{equation}
 T_c^{\mathrm{proj}}=\frac{U}{4N},\qquad
 \xi_{\mathrm{GL},0}^{\mathrm{proj}}=\ell_{\mathrm{proj}}.
 \label{eq:projected_limit}
\end{equation}
The mean-field (ladder instability) temperature linearly increases with the interaction $U$, while the GL coherence length is unchanged within the band projection as discussed in the previous study~\cite{ChenLaw2024}.

\subsection{Universal interband reduction of the GL coherence length}
\label{sec:analytic_universal}

Since $F_{00}>F_\Delta$ for every $T,\Delta>0$, Eq.~\eqref{eq:factorization} implies that the maximum Cooper eigenvalue is
\begin{equation}
 \lambda(\boldsymbol q,T)=F_\Delta(T)
 +[F_{00}(T)-F_\Delta(T)]m(\boldsymbol q).
 \label{eq:lambda_max}
\end{equation}
The full-band ladder instability is determined by $1-U\lambda(\boldsymbol0,T_c)=0$.  Writing $x\equiv\Delta/(2T_c)$ and using $m(0)=1/N$, we obtain
\begin{equation}
 \quad
 \frac{U}{\Delta}
 =\frac{2N}{x+(N-1)\tanh x}.
 \quad
 \label{eq:tc_universal}
\end{equation}
For $T$ close to $T_c$ and small $\boldsymbol q$, we introduce the static Gaussian inverse pair propagator
\begin{equation}
 \mathcal L^{-1}(\boldsymbol q,T)
 =\frac1U-\lambda(\boldsymbol q,T)
 =a\left(\frac{T}{T_c}-1\right)
 +c_iq_i^2+\cdots.
 \label{eq:GL_kernel}
\end{equation}
The amplitude of the GL correlation length in the chosen direction is defined by $\xi_{\mathrm{GL},0,i}^2=c_i/a$.  Differentiating Eq.~\eqref{eq:lambda_max} gives
\begin{align}
 a&=-T_c\,\partial_T\lambda(0,T)\big|_{T_c}
 =\frac{1+(N-1)\operatorname{sech}^2x}{4NT_c},
 \label{eq:coefficient_a}\\
 c_i&=-\frac12\partial_{q_i}^2\lambda(q_i\hat{\boldsymbol e}_i,T_c)\big|_{q_i=0}
 =\frac{\ell_{\mathrm{proj},i}^2}{4NT_c}
 \left(1-\frac{\tanh x}{x}\right).
 \label{eq:coefficient_c}
\end{align}
The central result is therefore
\begin{equation}
 \frac{\bigl(\xi_{\mathrm{GL},0,i}^{\mathrm{full}}\bigr)^2}
 {\bigl(\xi_{\mathrm{GL},0,i}^{\mathrm{proj}}\bigr)^2}
 =\frac{1-\tanh x/x}
 {1+(N-1)\operatorname{sech}^2x}.
 \label{eq:universal_ratio}
\end{equation}
This relation is valid within the bare ladder approximation for the family of Hamiltonians in Eq.~\eqref{eq:flattened_h}.  All dependence on the detailed Bloch wave functions enters through the reference scale $\ell_{\mathrm{proj},i}$, and the normalized reduction depends only on $N$ and $U/\Delta$.

For $x>0$ one has $0<\tanh x/x<1$ and $\operatorname{sech}^2x>0$.  Consequently,
\begin{equation}
 \qquad
 0<\xi_{\mathrm{GL},0,i}^{\mathrm{full}}
 <\xi_{\mathrm{GL},0,i}^{\mathrm{proj}},
 \qquad U>0,\ \Delta>0,
 \qquad
 \label{eq:strict_inequality}
\end{equation}
provided $\ell_{\mathrm{proj},i}>0$.  In particular, for an ideal Chern band satisfying $\xi_{\mathrm{GL},0}^{\mathrm{proj}}=\ell_{\mathrm{geom}}$, Eq.~\eqref{eq:strict_inequality} establishes $\xi_{\mathrm{GL},0}^{\mathrm{full}}<\ell_{\mathrm{geom}}$ within the same Gaussian approximation.  This inequality does not contradict the lower bounds on the quantum metric for an isolated flat band, and it concerns a full-multiband GL response coefficient.

\begin{figure}[thb]
 \centering
 \includegraphics[width=\columnwidth]{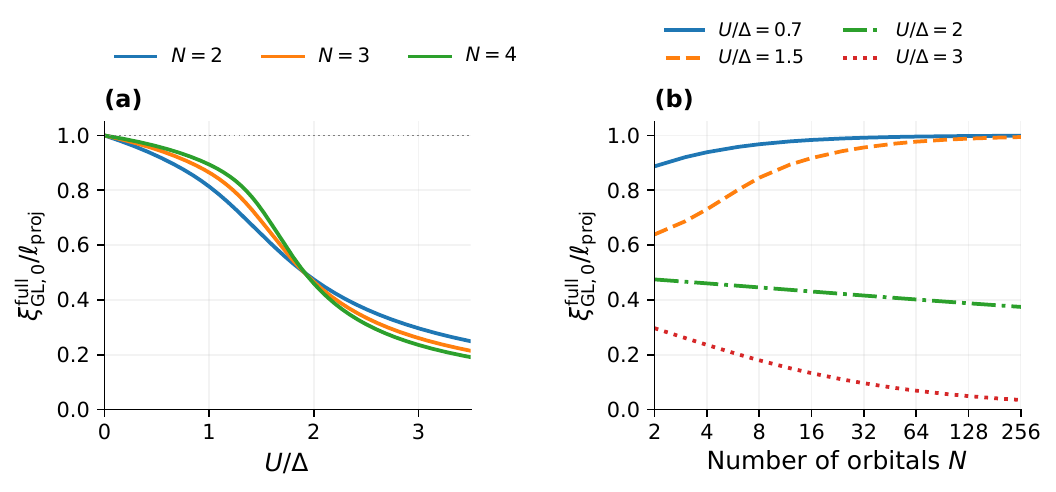}
 \caption{Common-gap multiband GL coherence length. (a) The full-band result normalized by the projected length as a function of $U/\Delta$ for $N=2,3,4$. The dotted line is the projected value, $\xi_{\mathrm{GL},0,i}^{\mathrm{full}}/
 \ell_{\mathrm{proj},i}=1$. (b) The same ratio against the orbital number for fixed values of $U/\Delta$. The opposite large-$N$ trends on the two sides of $U/\Delta=2$ follow from Eq.~\eqref{eq:N_infty_limit}.}
 \label{fig:universal}
\end{figure}

The weak-coupling expansion of Eq.~\eqref{eq:universal_ratio} reads
\begin{equation}
 \frac{\xi_{\mathrm{GL},0,i}^{\mathrm{full}\,2}}
 {\ell_{\mathrm{proj},i}^{2}}
 =1-\frac{U}{2N\Delta}
 +O\!\left(\frac{U^2}{\Delta^2}\right),
 \qquad \frac{U}{\Delta}\ll1.
 \label{eq:weak_expansion}
\end{equation}
For $N=2$ and $3$ the leading reductions are $-U/(4\Delta)$ and $-U/(6\Delta)$, respectively.  Figure~\ref{fig:universal} shows the complete analytic curves.  
Note that for $U/\Delta\gg1$, the ratio behaves as $\xi_{\mathrm{GL},0}^{\mathrm{full}}/\ell_{\mathrm{proj}}\sim2\Delta/(\sqrt{3N}\,U)$, although this strong-coupling limit is a property of the bare Gaussian approximation and would not be legitimate for general interaction strength.
In the formal $N\to\infty$ limit at fixed $u=U/\Delta$,
Eq.~\eqref{eq:universal_ratio} yields
\begin{equation}
 \lim_{N\to\infty}
 \frac{\xi_{\mathrm{GL},0}^{\mathrm{full}}}
      {\ell_{\mathrm{proj}}}
 =\begin{cases}
 1,&0<u<2,\\
 0,&u\ge2.
 \end{cases}
 \label{eq:N_infty_limit}
\end{equation}
The large-\(N\) limit reveals two qualitatively different mechanisms for the pairing instability, depending on the ratio \(U/\Delta\) as seen in Fig.~\ref{fig:universal} (b). For \(U/\Delta<2\), the remote-band contribution to the Cooper pairing susceptibility remains insufficient to satisfy the Thouless criterion, even at zero temperature. The instability therefore relies on the \(1/T\) divergence associated with the target flat band. As \(N\) increases, the transition temperature decreases as \(T_c\propto 1/N\), and the temperature and momentum dependence of the critical pairing mode becomes dominated by the flat-band contribution. Consequently, the full-band GL coherence length approaches its projected value.
For \(U/\Delta>2\), by contrast, the remote bands alone can satisfy the Thouless criterion at a finite temperature in the large-\(N\) limit. The target flat band is then no longer essential for the pairing instability, and its contribution to the momentum dependence of the Cooper pairing  susceptibility is suppressed as \(1/N\). As a result, the squared GL coherence length decreases as \(1/N\) and vanishes in this limit. 
This is valid within the ladder approximation, and it would be important to properly take superconducting fluctuations into account especially at large $U$ for further understanding.

The factorization in Eq.~\eqref{eq:factorization} requires a common remote-band energy.  In the next subsection, we show that general remote spectra give rise to additional terms whose signs need not favor shortening.

\subsection{Nondegenerate and dispersive remote bands}
\label{sec:general_remote}

We now relax the common-gap condition in Eq.~\eqref{eq:flattened_h} without changing the flat target
band or its Bloch projector.  The spin-up Hamiltonian is
\begin{equation}
 h_\uparrow(\boldsymbol k)
 =\sum_{a=1}^{N-1} \varepsilon_a(\boldsymbol k)P_a(\boldsymbol k),
 \quad |\varepsilon_a(\boldsymbol k)|\ge\Delta_{\min}>0,
 \label{eq:general_remote_h}
\end{equation}
where $P_0=P$, the $P_a$ are mutually orthogonal rank-one
projectors, and $\sum_{a=0}^{N-1}P_a=1_N$.
The target band is flat $\varepsilon_0=0$, while the remote energies can be distinct and momentum dependent.  The
assumption $\Delta_{\min}>0$ allows an asymptotic expansion for
$T\ll\Delta_{\min}$.  The target-band projected kernel $M(\boldsymbol q)$,
and therefore $\ell_{\mathrm{proj},i}$, are unchanged by modifications
of the $E_a$ that preserve $P_0$.

Because of the energy separation $|\varepsilon_a|\geq \Delta_{\mathrm{min}}>0$,
the low-temperature Cooper pairing susceptibility (Eq.~\eqref{eq:pair_bubble}) can be approximated up to exponentially small thermal corrections,
\begin{equation}
 \boldsymbol\Pi(\boldsymbol q,T)
 =\frac{\boldsymbol M(\boldsymbol q)}{4T}
  +\boldsymbol B(\boldsymbol q)
  +O(e^{-\Delta_{\min}/T}/T),
 \label{eq:MB_separation}
\end{equation}
where $B$ collects intermediate states with at least one particle in a
remote band.  In terms of the one-particle energies at
$\boldsymbol k_\pm=\boldsymbol k\pm\boldsymbol q/2$, its weights are
\begin{equation}
 \begin{aligned}
 F^{(0)}_{0a}&=\frac{1}{2\epsilon_a(\boldsymbol k_-)},\quad
 F^{(0)}_{a0}=\frac{1}{2\epsilon_a(\boldsymbol k_+)},\\
 F^{(0)}_{ab}&=\left\{
\begin{array}{ll}
\frac{1}{\epsilon_a(\boldsymbol k_+)+\epsilon_b(\boldsymbol k_-)}, & (\varepsilon_a\varepsilon_b>0),\\
0, & (\varepsilon_a\varepsilon_b<0)
\end{array}
\right.
\quad a,b\neq 0,
 \end{aligned}
 \label{eq:remote_weights}
\end{equation}
where $\epsilon_a=|\varepsilon_a|$.
Writing $|v(\boldsymbol q)\rangle$ for the normalized dominant
eigenvector of $M(\boldsymbol q)$, nondegenerate eigenvalue
perturbation theory gives
\begin{align}
 \lambda(\boldsymbol q,T)
 &=\frac{m(\boldsymbol q)}{4T}
   +b(\boldsymbol q)+O(T),\nonumber\\
 b(\boldsymbol q)
 &=\langle v(\boldsymbol q)|B(\boldsymbol q)
                       |v(\boldsymbol q)\rangle.
 \label{eq:b_general}
\end{align}
Here $O(T)$ represents higher-order perturbation terms arising from mixing between projected-pairing modes in
the full susceptibility, even though the single-particle thermal
corrections in Eq.~\eqref{eq:MB_separation} are exponential.
If $b(q_i\hat{\boldsymbol e}_i)=b(0)+\beta_iq_i^2+O(q_i^4)$,
comparison of the thermal and momentum coefficients in Eq.~\eqref{eq:GL_kernel} yields
\begin{equation}
 \quad
 (\xi_{\mathrm{GL},0,i}^{\mathrm{full}})^2
 =\ell_{\mathrm{proj},i}^2-U\beta_i+O(U^2),
 \quad U\ll\Delta_{\min}.\quad
 \label{eq:beta_definition}
\end{equation}
Thus the sign of the leading correction is determined by the
regular Cooper kernel, and it is not fixed by the number of
remote bands.

A simple expression for \(\beta_i\) is obtained when the uniform pairing mode satisfies two symmetry conditions. Writing \(\boldsymbol M(q_i\hat{\boldsymbol e}_i)=\boldsymbol M_0+q_i\boldsymbol M_1+O(q_i^2)\), we assume \(\boldsymbol M_1|e\rangle=0\) and \(\boldsymbol B(0)|e\rangle=b_0|e\rangle\). The first condition ensures that the normalized dominant eigenvector satisfies \(|v(q_i\hat{\boldsymbol e}_i)\rangle=|e\rangle+O(q_i^2)\). The second condition then eliminates the contribution of this eigenvector correction to the quadratic coefficient of \(b(\boldsymbol q)\). Consequently, \(\beta_i\) is given by the \(q_i^2\) coefficient of \(\langle e|\boldsymbol B(q_i\hat{\boldsymbol e}_i)|e\rangle\). Both conditions hold for the Li–Wu and Kapit–Mueller models considered in the next section, as discussed in Appendix~\ref{app:embedding_symmetry}.
We introduce the interband metric components
\begin{equation}
 g_{ab,i}(\boldsymbol k)
 =|\langle u_a(\boldsymbol k)|\partial_{k_i}u_b(\boldsymbol k)
    \rangle|^2,\quad a\ne b.
 \label{eq:interband_metric}
\end{equation}
Since $\sum_{a>0}g_{0a,i}=g_{ii}$, these components resolve the
quantum metric of the target band by remote band.  The uniform-mode
matrix element of the regular kernel is
\begin{equation}
 \begin{split}
 \langle e|B(\boldsymbol q)|e\rangle
 =\frac1N\biggl\langle
 \sum_{(a,b)\ne(0,0)}F_{ab}^{(0)}
 \operatorname{tr}[P_a(\boldsymbol k_+)P_b(\boldsymbol k_-)]
 \biggr\rangle.
 \end{split}
 \label{eq:B_trace}
\end{equation}
The relation for small-$q_i$
\begin{equation}
 \begin{aligned}
 \operatorname{tr}[P_a(\boldsymbol k_+)P_b(\boldsymbol k_-)]
 ={}&\delta_{ab}+q_i^2\biggl[(1-\delta_{ab})g_{ab,i}\\
 &-\delta_{ab}\sum_{c\ne a}g_{ac,i}\biggr]
 +O(q_i^3)
 \end{aligned}
 \label{eq:interband_overlap}
\end{equation}
then gives three physically distinct terms,
\begin{widetext}
\begin{equation}
 \displaystyle
 \beta_i=\frac{1}{N}\left\{
 \underbrace{\frac12\sum_{a>0}
    \left\langle\frac{g_{0a,i}}{\epsilon_a}\right\rangle}_{\text{target--remote geometric term}}
 -\underbrace{\frac18\sum_{a>0}
    \left\langle\frac{(\partial_i \varepsilon_a)^2}{\epsilon_a^3}\right\rangle}_{\text{remote-band dispersion}}
 -\underbrace{\frac12\sum_{0<a<b}
    \left\langle\frac{(\varepsilon_a-\varepsilon_b)^2g_{ab,i}}{\epsilon_a\epsilon_b(\epsilon_a+\epsilon_b)}\right\rangle}_{\text{remote--remote geometric term}}
 \right\}. 
 \label{eq:beta_general}
\end{equation}
\end{widetext}
Here energies and metric components under a Brillouin-zone average
have the same momentum argument.  The first term is nonnegative and
shortens $\xi_{\mathrm{GL},0}^2$, whereas the last two terms are
nonpositive and lengthen it.  The remote--remote term is possible
for $N\ge3$ and remains nonzero even for individually flat remote
bands at unequal energies.  

To see the origin of the velocity term, the diagonal remote--remote
weight expands as
\begin{equation}
 \frac{1}{\epsilon_a(\boldsymbol k_+)+\epsilon_a(\boldsymbol k_-)}
 =\frac{1}{2\epsilon_a}-\frac{q_i^2\partial_i^2\epsilon_a}{16\epsilon_a^2}
 +O(q_i^4).
 \label{eq:remote_energy_expansion}
\end{equation}
Periodicity of the Brillouin zone then implies
\begin{equation}
 \left\langle\frac{\partial_i^2\epsilon_a}{\epsilon_a^2}\right\rangle
 =2\left\langle\frac{(\partial_i\epsilon_a)^2}{\epsilon_a^3}\right\rangle
=2\left\langle\frac{(\partial_i\varepsilon_a)^2}{\epsilon_a^3}\right\rangle.
 \label{eq:remote_IBP}
\end{equation}
The relative remote-band metric contribution follows by combining
the two off-diagonal channels $(a,b)$ and $(b,a)$ with the diagonal
$(a,a)$ and $(b,b)$ overlap losses.  This decomposition makes
explicit why the universal inequality
\eqref{eq:strict_inequality} cannot be extended to arbitrary
remote-band dispersions.

For a single remote band ($N=2$), Eq.~\eqref{eq:beta_general}
reduces to
\begin{equation}
 \displaystyle
 \beta_i=\frac14\left\langle\frac{g_{ii}}{\epsilon}\right\rangle
 -\frac1{16}\left\langle\frac{(\partial_i\varepsilon)^2}{\epsilon^3}\right\rangle.
 \label{eq:beta_two_band}
\end{equation}
This formula will explain the sign reversal found in the Li--Wu
model in Sec.~\ref{sec:application_liwu}.  For a common dispersive
remote energy, $\varepsilon_a(\boldsymbol k)=\varepsilon(\boldsymbol k)$, one instead finds
\begin{equation}
 \displaystyle
 \beta_i=\frac{1}{2N}
  \left\langle\frac{g_{ii}}{\epsilon}\right\rangle
 -\frac{N-1}{8N}
  \left\langle\frac{(\partial_i\varepsilon)^2}{\epsilon^3}\right\rangle.
 \label{eq:beta_common_dispersion}
\end{equation}
The geometric correction is suppressed by $1/N$, but the
band-velocity term has a nonzero large-$N$ limit when $E$ is held
fixed.  Thus increasing the number of remote bands need not enhance
the reduction, and it can favor a positive correction to
$\xi_{\mathrm{GL},0}^2$, which can be compared with the concrete model calculations in the previous studies~\cite{Iskin2023,Iskin2024,ThuminBouzerar2025,EldenIskin2026}.  
For $\varepsilon_a=\Delta$, both negative terms
vanish and Eq.~\eqref{eq:beta_general} gives
$\beta_i=\bar g_{ii}/(2N\Delta)$, consistently with
Eq.~\eqref{eq:weak_expansion} whenever
$\ell_{\mathrm{proj},i}^2=\bar g_{ii}$.

\section{Applications to ideal Chern flat-band models}
\label{sec:applications}

We now examine the remote-band correction and the effect of a finite
target-band width in two lattice models, the two-band honeycomb-lattice
Li--Wu model~\cite{LiWu2026} and the three-band square-lattice
Kapit--Mueller (KM) model~\cite{KapitMueller2010}.  Each model is
modified in two distinct ways.  First, we shift the energies of its
remote bands without changing the projector onto the target band,
which isolates the remote-band effect on the GL coherence length.
Second, we reduce the longer-range hopping amplitudes, thereby giving
the target band a finite width $W$ and generally changing its Bloch
projector, which tests the finite-bandwidth effect.

In both models we use time-reversal-related spin species,
$h_\downarrow(-\bm k)=h_\uparrow(\bm k)^*$, and the onsite
attraction in Eq.~\eqref{eq:interaction}.  For the ideal and
remote-band-shifted models, the effective chemical potential is fixed
at the target-band energy, set to zero.  For the finite-width models
it is placed at the Brillouin-zone average of the target-band energy. 
At each
$U$, the instability temperature follows from
$U\lambda_{\max}[\bm\Pi(\bm0,T_c)]=1$, and
$\xi_{\mathrm{GL},0}$ is obtained from the momentum curvature and
temperature derivative of the same pairing eigenvalue.  All results
are obtained within the ladder approximation as in the previous studies~\cite{ChenLaw2024,Iskin2023,Iskin2024}.  
We have also checked the fixed-filling condition corresponding to a half-filled target flat band, where the chemical potential is adjusted using the normal-state number equation. For the original Li–Wu and Kapit–Mueller models, the resulting GL coherence lengths remain close to those obtained at fixed chemical potential, with deviations of only a few percent even at \(U/J=4\).
Throughout this section, $a$ and
$J$ denote the lattice spacing and characteristic hopping-energy
scale of the model under consideration, respectively.

It is useful to distinguish the two differences
\begin{align}
 \delta\xi_{\mathrm{rem}}
 &\equiv \xi_{\mathrm{GL},0}^{\mathrm{full}}
        -\xi_{\mathrm{GL},0}^{\mathrm{proj}},
\qquad \delta\xi_{\mathrm{band}}\equiv \xi_{\mathrm{GL},0}^{\mathrm{proj}}
        -\ell_{\mathrm{geom}} \nonumber\\
 &\qquad\qquad \delta\xi_{\mathrm{geom}}
 \equiv\delta\xi_{\mathrm{rem}}+\delta\xi_{\mathrm{band}}.
 \label{eq:app_length_decomposition}
\end{align}
Here ``full'' and ``proj'' refer to the full multiband and
target-band-projected ladders, each evaluated at its own Thouless
temperature.  In an ideal flat band, the projected length equals
$\ell_{\mathrm{geom}}$ for both models, so
$\delta\xi_{\mathrm{band}}=0$.  At finite $W$ the distinction in
Eq.~\eqref{eq:app_length_decomposition} is essential and
$\delta\xi_{\mathrm{geom}}>0$ does not by itself imply a positive
remote-band correction.

\subsection{Two-band honeycomb-lattice Li--Wu model}
\label{sec:application_liwu}

\begin{figure}[thb]
 \centering
 \includegraphics[width=\columnwidth]{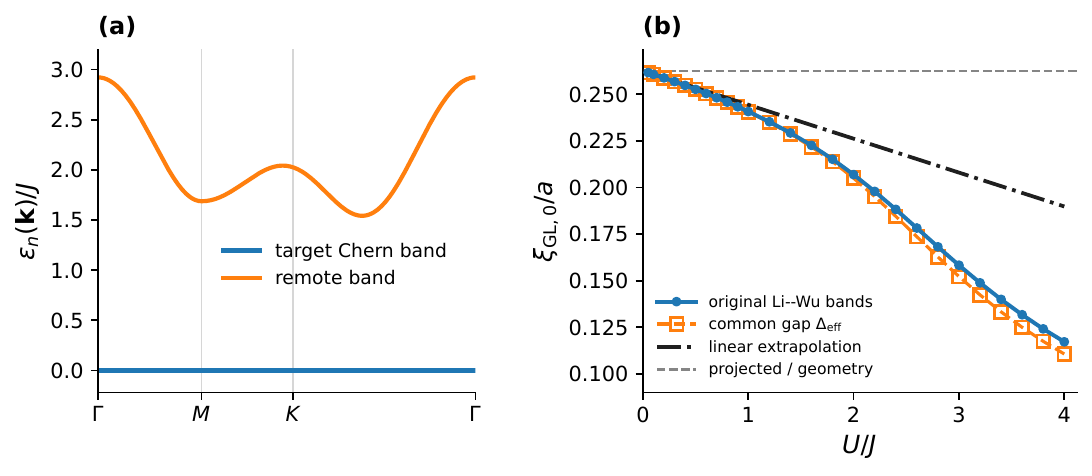}
\caption{\label{fig:liwu_baseline}
Two-band honeycomb-lattice Li--Wu model in the ideal target-band limit.
(a) The flat target band and the dispersive remote band along a high-symmetry path.
(b) GL coherence length versus onsite attraction for
original dispersive remote-band energies and for a spectrally
flattened remote band at the effective gap
$\Delta_{\mathrm{eff}}=1.81J$, chosen by matching the
weak-coupling coefficient $\beta_{\mathrm{LW}}$.
The dash-dotted line represents the linear extrapolation based on the analytical weak-coupling coefficient $\beta_{\rm LW}\simeq 0.00955a^2/J$.
The dashed horizontal line denotes $\xi_{\mathrm{GL},0}^{\mathrm{proj}}=\ell_{\mathrm{geom}}$.}
\end{figure}

We first consider the Gaussian-hopping honeycomb lattice model of
Ref.~\cite{LiWu2026}, with its hopping normalization $J$.
The original Chern-band construction is supplemented by its
time-reversed spin partner and the local attraction considered here.
The target band is essentially perfectly flat and has Chern number
$C_0=+1$ for the spin-up fermions, while the remote band is dispersive with $C_1=-1$.
Measured from the target-band energy, the upper-band dispersion
$\varepsilon(\bm k)$ has Brillouin-zone average $2J$ and minimum
$\Delta_{\min}\simeq1.46J$.  The averaged quantum metric gives 
\begin{equation}
 \bar g_{xx}=\bar g_{yy}=\frac{\sqrt3}{8\pi}a^2,
 \qquad
 \ell_{\mathrm{geom}}
 =\sqrt{\frac{\sqrt3}{8\pi}}\,a\simeq0.263a,
 \label{eq:liwu_metric}
\end{equation}
which is also the projected coherence length $\xi_{\mathrm{GL},0}^{\mathrm{proj}}$ for the flat band.
We retain real-space hoppings over primitive translations
$\bm R=m\bm R_1+n\bm R_2$ with $|m|,|n|\le5$, for which the residual target-band width is negligibly small.
The band structure and the full-band ladder length as a function of
attraction are shown in Fig.~\ref{fig:liwu_baseline}.
For the original dispersive remote band,
$\xi_{\mathrm{GL},0}^{\mathrm{full}}=0.261a$ at $U/J=0.1$,
smaller than the projected value $0.263a$.
To compare with the spectrally flattened model, we fix the remote-band energy
$\Delta_{\mathrm{eff}}$ by matching the coefficient of the weak-coupling expansion
$(\xi_{\mathrm{GL},0}^{\mathrm{full}})^2
=\ell_{\mathrm{geom}}^2-U\beta_{\mathrm{LW}}+O(U^2)$.
For two bands, the common-gap formula gives
$\beta_{\mathrm{flat}}=\bar g_{xx}/(4\Delta_{\mathrm{eff}})$.
The original LW dispersion yields
$\beta_{\mathrm{LW}}\simeq0.00954a^2/J$,
so that $\Delta_{\mathrm{eff}}\simeq1.81J$.
The resulting two curves have identical
$U$-linear corrections by definition, and remain very close over the range
shown in Fig.~\ref{fig:liwu_baseline}(b).
Although only the leading weak-coupling coefficient is matched, the two models exhibit remarkably similar GL coherence lengths over a broad range of interaction strengths, indicating that the net effects of higher-order corrections remain close.

\paragraph{Remote-band effect.---}
For this two-band model the weak-coupling formula in
Eq.~\eqref{eq:beta_two_band} becomes
\begin{equation}
 \beta_{\mathrm{LW}}
 =\frac14\left\langle\frac{g_{xx}}{\epsilon}\right\rangle_{\mathrm{BZ}}
 -\frac1{16}\left\langle
 \frac{(\partial_{k_x}\varepsilon)^2}{\epsilon^3}\right\rangle_{\mathrm{BZ}},
 \label{eq:liwu_beta_total}
\end{equation}
so that
$(\xi_{\mathrm{GL},0}^{\mathrm{full}})^2
=\ell_{\mathrm{geom}}^2-U\beta_{\mathrm{LW}}+O(U^2)$.
For the unmodified Gaussian-hopping model, the two terms in
Eq.~\eqref{eq:liwu_beta_total} contribute $+0.01015$ and
$-0.000607$, respectively, in units of $a^2/J$, giving
$\beta_{\mathrm{LW}}=+0.00955a^2/J$.
Equivalently, the mixed and excited--excited Cooper channels
contribute $+0.02031$ and $-0.01076$ to the same coefficient, giving
$\beta_{\mathrm{LW}}=+0.00955a^2/J$ and therefore shortening the coherence length.

To isolate the role of the upper-band energy, we introduce an energy shift
\begin{equation}
 h_{\delta}^{\mathrm{LW}}(\bm k)
 =[\varepsilon(\bm k)+\delta]\,[1_2-P_0(\bm k)],
 \qquad \varepsilon(\bm k)+\delta>0.
 \label{eq:liwu_gap_shift}
\end{equation}
This operation fixes $P_0(\bm k)$ and its quantum metric while
shifting the entire remote dispersion by $\delta$.  
A related approach was employed in the previous study~\cite{Huhtinen2022}, where the effects of band touching on flat-band superconductivity were investigated by modifying dispersive bands while preserving the Bloch wave functions of the flat band. 
Band-touching effects have also been discussed in the pyrochlore-Hubbard model, where the flat bands touch a dispersive band~\cite{Iskin2024_2}. In contrast, we focus on the Gaussian GL coherence length and identify the competing geometric and dispersive contributions responsible for the remote-band correction. 
Throughout our analysis, the target band remains isolated, with a finite gap \(\Delta_{\min}>0\).

\begin{figure}[thb]
 \centering
 \includegraphics[width=\columnwidth]{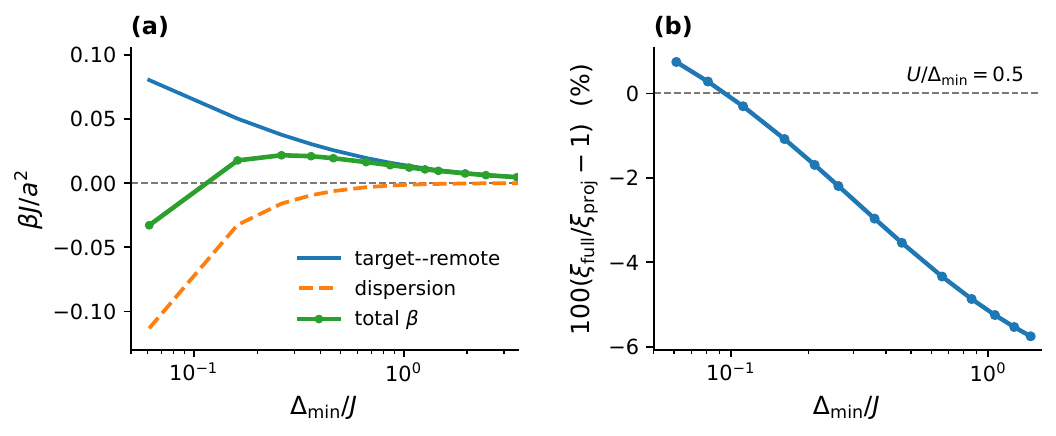}
 \caption{\label{fig:liwu_shift}Remote-band shift in the two-band
 Li--Wu model, keeping the target-band projector fixed.
 (a) Decomposition of the leading coefficient $\beta_{\mathrm{LW}}$
 into geometric and remote-dispersion contributions, plotted against
 the shifted minimum gap.  (b) The
 relative change $100(\xi_{\mathrm{full}}/\xi_{\mathrm{proj}}-1)$
 at $U/\Delta_{\min}=0.5$, where the zero line denotes the projected
 result.  The horizontal axes are logarithmic.}
\end{figure}

Figure~\ref{fig:liwu_shift}(a)
shows that decreasing the gap enhances the negative band-velocity
term sufficiently to reverse the sign of $\beta_{\mathrm{LW}}$.
For $\delta=-1.4J$, the minimum gap is approximately $\Delta_{\mathrm{min}}\simeq 0.0611J$
and $\beta_{\mathrm{LW}}\simeq-0.0329a^2/J$.
The full ladder confirms the enhancement at finite interaction:
at $U/\Delta_{\min}=0.5$ it yields
$\xi_{\mathrm{GL},0}^{\mathrm{full}}\simeq0.265a$,
slightly above the unchanged projected value $0.263a$
[Fig.~\ref{fig:liwu_shift}(b)].  The coupling varies with the gap
in this plot, as specified by the fixed ratio
$U/\Delta_{\min}=0.5$, while the weak-coupling coefficient $\beta_{\mathrm{LW}}$
in panel (a) identifies the sign of the remote-band correction.
While reducing the remote-band gap can enhance the superfluid weight and BKT transition temperature, as demonstrated in Ref.~\cite{Huhtinen2022}, we find that it can also increase the Gaussian GL coherence length. These results are not contradictory, since the superfluid weight and GL coherence length characterize different aspects of superconductivity. Within conventional GL theory, the latter increase would correspond to a mean-field upper critical field extrapolated to zero temperature, $H_{c2}^{\mathrm{GL}}(T=0)=\Phi_0/(2\pi\xi_{\mathrm{GL},0}^2)$ with the flux quanta $\Phi_0$. A quantitative comparison requires evaluating both quantities within the same microscopic framework.


\begin{figure}[thb]
 \centering
 \includegraphics[width=\columnwidth]{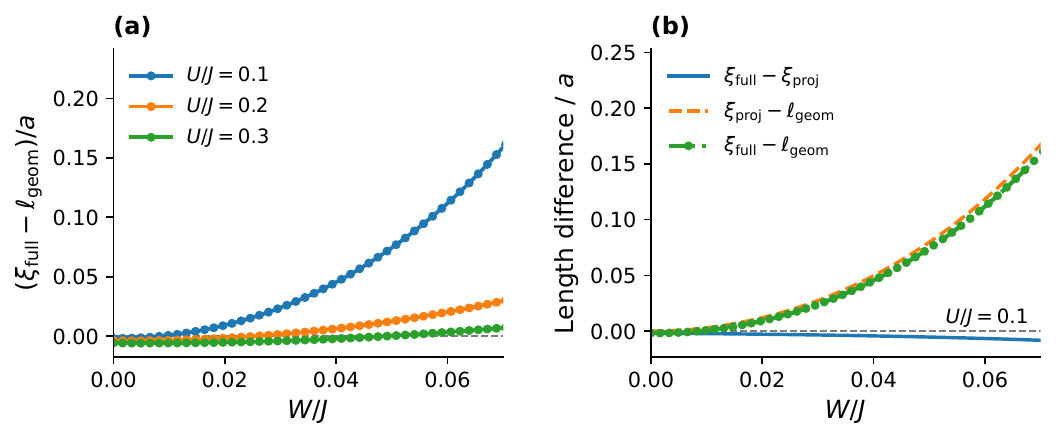}
 \caption{\label{fig:liwu_width}Finite-bandwidth effect in the
 Li--Wu model under the long-range hopping rescaling
 Eq.~\eqref{eq:liwu_longrange_rescale}.
 (a) Full-band GL length measured relative to the geometric length
 for $U/J=0.1,0.2,0.3$.
 (b) At $U/J=0.1$, decomposition into the remote-band correction,
 the projected finite-bandwidth correction, and their sum, as in
 Eq.~\eqref{eq:app_length_decomposition}.  All lengths use the
 geometric scale of the corresponding finite-width band.}
\end{figure}

\paragraph{Finite-bandwidth effect.---}
We next modify the hopping amplitudes while preserving the original
nearest-neighbor terms,
\begin{equation}
 t_{ij}(s)=t_{ij}^{\mathrm{NN}}
             +s\,t_{ij}^{\mathrm{long}},\qquad 0<s\le1,
 \label{eq:liwu_longrange_rescale}
\end{equation}
where $t^{\mathrm{long}}$ contains all hoppings beyond nearest
neighbors.  Unlike Eq.~\eqref{eq:liwu_gap_shift}, this deformation
changes the target-band dispersion and its projector.  For
$s=0.99$ the width is $W/J\simeq0.0164$, while the geometric
length remains approximately $0.263a$.
At $U/J=0.1$ for example, we find $\ell_{\mathrm{geom}}/a\simeq0.263,\
 \xi_{\mathrm{GL},0}^{\mathrm{proj}}/a\simeq0.271,\
 \xi_{\mathrm{GL},0}^{\mathrm{full}}/a\simeq0.268.$
Thus the full-band coherence length exceeds the geometric scale although it
remains below the corresponding projected coherence length.
Figure~\ref{fig:liwu_width}(a) shows the dependence of
$\delta\xi_{\mathrm{geom}}$ on the target-band width for three
attractions, and panel (b) separates the two contributions in
Eq.~\eqref{eq:app_length_decomposition}.  The remote bands
continue to shorten the GL coherence length in the displayed interval, while
the band-dispersion contribution can dominate and produce
$\xi_{\mathrm{GL},0}^{\mathrm{full}}>\ell_{\mathrm{geom}}$.

\subsection{Three-band square-lattice Kapit--Mueller model}
\label{sec:application_km}

We now turn to the KM model~\cite{KapitMueller2010}, with opposite
fluxes $\phi_\uparrow=+1/3$ and $\phi_\downarrow=-1/3$ of the flux
quantum per plaquette.  The magnetic unit cell contains three
sites. The target band has Chern number $C_0=-1$ in our gauge and
is separated from two dispersive remote bands by a gap of order $J$.
We include hoppings over site displacements satisfying
$|X|,|Y|\le4$ in units of $a$, 
for which the band width is negligible.
The physical positions of the three magnetic orbitals are used in the Bloch derivatives.  In the ideal
limit,
\begin{equation}
 \bar g_{xx}=\bar g_{yy}=\frac{3}{4\pi}a^2,
 \qquad
 \ell_{\mathrm{geom}}=\sqrt{\frac{3}{4\pi}}\,a
 \simeq0.489a,
 \label{eq:km_metric}
\end{equation}
which numerically coincides with the projected coherence length $\xi_{\mathrm{GL},0}^{\mathrm{proj}}$.

\begin{figure}[thb]
 \centering
 \includegraphics[width=\columnwidth]{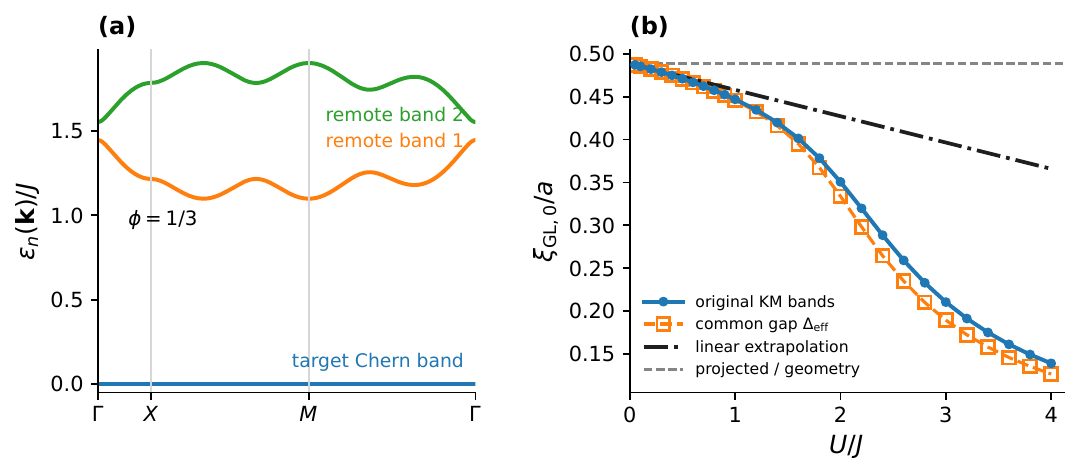}
 \caption{\label{fig:km_baseline} Three-band Kapit--Mueller (KM) model. (a) Single-particle band structure along the \(\Gamma\)--\(X\)--\(M\)--\(\Gamma\) path in the magnetic Brillouin zone. The target-band energy is shifted to zero. (b) GL coherence length \(\xi_{\mathrm{GL},0}\) as a function of \(U/J\). The original three-band result is compared with that obtained by flattening the two remote bands to a common energy \(\Delta_{\mathrm{eff}}\simeq 1.33J\). 
The dash-dotted line represents the linear extrapolation based on the analytical weak-coupling coefficient $\beta_{\rm KM}\simeq 0.0300a^2/J$.
The horizontal dashed line denotes the projected coherence length \(\xi_{\mathrm{GL},0}^{\mathrm{proj}}=\ell_{\mathrm{geom}}\) in the ideal flat-band limit.
}
\end{figure}

At weak coupling the original KM bands yield
\begin{equation}
 \frac{(\xi_{\mathrm{GL},0}^{\mathrm{full}})^2}{a^2}
 =\frac{3}{4\pi}-0.0300\,\frac{U}{J}
 +O\!\left(\frac{U^2}{J^2}\right).
 \label{eq:km_weak_length}
\end{equation}
The target--remote geometric, remote-dispersion, and remote--remote
geometric terms in Eq.~\eqref{eq:beta_general} contribute
$+0.0328$, $-0.000842$, and $-0.00197$, respectively, in
units of $a^2/J$, leading to $\beta_{\mathrm{KM}}\simeq+0.0300a^2/J$.  
The resulting full-band coherence length is $\xi_{\mathrm{GL},0}^{\mathrm{full}}\simeq0.479a$ at
$U/J=0.3$, which is shorter than $\ell_{\mathrm{geom}}\simeq0.489a$.
As an illustrative comparison with the analytic common-gap model,
we spectrally flatten the two remote bands to a common energy
$\Delta_{\mathrm{eff}}\simeq1.33J$ which is chosen to
match the coefficient $0.0300$ in
Eq.~\eqref{eq:km_weak_length}. The resulting GL curve closely follows that of the
original upper-band spectrum [Fig.~\ref{fig:km_baseline}].

\begin{figure}[thb]
 \centering
 \includegraphics[width=\columnwidth]{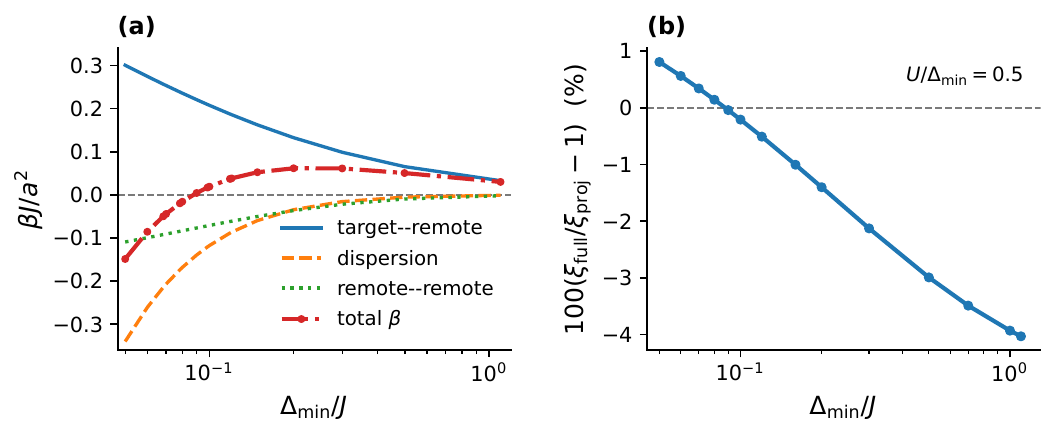}
 \caption{\label{fig:km_shift}Remote-band shift in the three-band
 KM model at fixed target-band projector.
 (a) Contributions to $\beta_{\mathrm{KM}}$ from target--remote
 geometry, remote-band dispersion, and remote--remote geometry, along
 with their sum.  The latter changes sign as the minimum gap is
 reduced.  (b) Finite-coupling relative change
 $100(\xi_{\mathrm{full}}/\xi_{\mathrm{proj}}-1)$ at
 $U/\Delta_{\min}=0.5$.  Both panels use a logarithmic horizontal
 axis.}
\end{figure}

\paragraph{Remote-band effect.---}
To parallel the analysis on the LW model, we shift both remote bands of the KM model by
the same energy,
\begin{equation}
 h_{\delta}^{\mathrm{KM}}(\bm k)
 =h_{\mathrm{KM}}(\bm k)
 +\delta[1_3-P_0(\bm k)],
 \label{eq:km_shift}
\end{equation}
with all remote-band energies kept positive.  This retains the
target-band projector and quantum metric, as well as the energy
difference between the two remote bands.  The original minimum gap
is approximately $1.10J$.  The decomposition of the low-$U$
coefficient according to Eq.~\eqref{eq:beta_general} is plotted in
Fig.~\ref{fig:km_shift}(a).  Near
$\Delta_{\min}/J=0.080$, the three contributions are approximately $\beta_{\mathrm{KM}}J/a^2
 \simeq 0.2359-0.1684-0.0834=-0.0159.$
The negative remote--remote geometric contribution is important:
without it, the two remaining terms would still give a positive
coefficient at this gap.  Thus the sign reversal is not unique to a
two-band model and, in this example, depends crucially on the geometry
between the two excited bands.  The full ladder gives
$\xi_{\mathrm{GL},0}^{\mathrm{full}}/a\simeq0.4893$
at $\Delta_{\min}/J=0.080$ and $U/\Delta_{\min}=0.5$,
slightly above the unchanged projected value $\xi_{\mathrm{GL},0}^{\mathrm{proj}}/a\simeq 0.4886$.
Figure~\ref{fig:km_shift}(b) shows the finite-$U$ sign change
on the same normalized basis used for the LW model.  
Thus, as in the LW model, reducing the remote-band gap sufficiently can enhance the GL coherence length beyond its band-projected value, although the remote–remote geometric contribution plays an essential role in the present three-band model.

\begin{figure}[thb]
 \centering
 \includegraphics[width=\columnwidth]{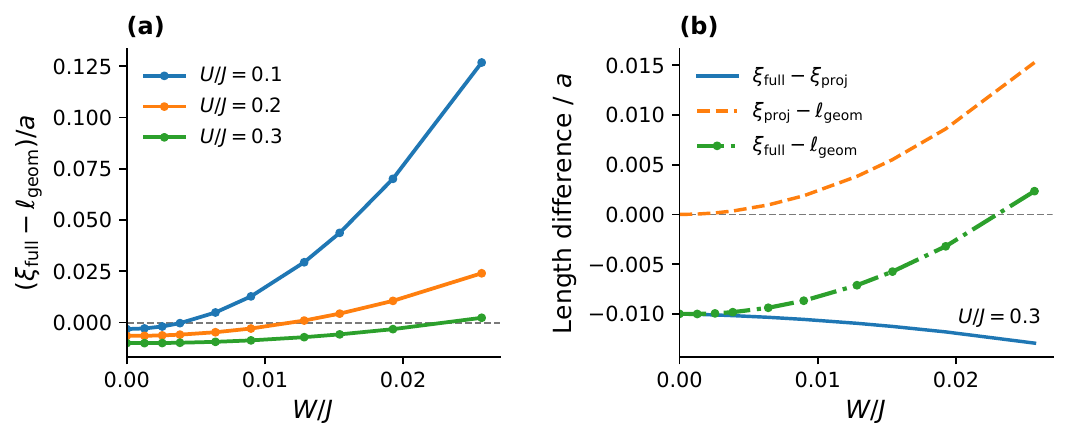}
 \caption{\label{fig:km_width}Finite-bandwidth effect in the KM
 model obtained by rescaling long-range hoppings beyond nearest
 neighbors.  (a) Full GL coherence length relative to the corresponding
 target-band geometric length for three attractions.
 (b) Decomposition at $U/J=0.3$ into the remote-band correction,
 projected-bandwidth correction, and their sum.  In the displayed
 range the remote bands shorten the length even where the full
 length exceeds the geometric value.}
\end{figure}

\paragraph{Finite-bandwidth effect.---}
We next rescale the KM hopping amplitudes beyond nearest neighbors
by the same rule as Eq.~\eqref{eq:liwu_longrange_rescale}, keeping
nearest-neighbor terms fixed.  For $s=0.95$ and $0.90$ the
target-band widths are $W/J\simeq0.0128$ and $0.0257$,
respectively.  The modification changes the Bloch projector only
slightly, while the projected coherence length can increase substantially
at small $U$.  Figure~\ref{fig:km_width}(a) presents the full-band
coherence length relative to the geometric scale as $W$ is varied for three
fixed attractions, and panel (b) resolves the two terms in
Eq.~\eqref{eq:app_length_decomposition}.
At $s=0.90$ and $U/J=0.3$, for example, $\ell_{\mathrm{geom}}/a\simeq0.489,\
 \xi_{\mathrm{GL},0}^{\mathrm{proj}}/a\simeq0.504,\
 \xi_{\mathrm{GL},0}^{\mathrm{full}}/a\simeq0.491$.
The resulting excess over the geometric length is due to the
finite-bandwidth contribution; the remote-band correction remains
negative.  At the same coupling but $s=0.95$, one finds instead
$\xi_{\mathrm{GL},0}^{\mathrm{full}}\simeq0.481a$,
which is below $\ell_{\mathrm{geom}}\simeq0.489a$.
Hence the observed crossing of the geometric scale is not a sign
reversal of $\delta\xi_{\mathrm{rem}}$.

The two models therefore exhibit the same two distinct
mechanisms.  At fixed target-band projector, shifting the remote
bands can reverse the sign of the genuine multiband correction,
where remote-band velocities compete with the positive geometric
contribution, and in KM model the remote--remote geometry is essential.
When the target band is instead made dispersive, the projected length
can grow above the geometric scale even while the remote bands
continue to shorten the full-band length relative to the projected
one.  Keeping these two comparisons separate is necessary for
identifying the origin of the resulting GL coherence length.

\section{Summary and discussion}
\label{sec:summary}

We have investigated the role of remote bands in determining the Ginzburg–Landau (GL) coherence length of flat-band superconductors, focusing on the extent to which a geometric length obtained from band projection provides a reliable description of the full multiband response. Within the ladder approximation, we derived a simple relation between the full multiband GL coherence length and its band-projected counterpart for an \(N\)-orbital model with degenerate, dispersionless remote bands. This relation demonstrates that remote bands necessarily shorten the GL coherence length in the spectrally flattened common-gap model, even though the Bloch projector and quantum geometry of the target flat band remain unchanged.

We then extended the analysis to nondegenerate and dispersive remote bands. In the weak-coupling regime, the leading correction to the GL coherence length is governed by the momentum dependence of the regular part of the Cooper pair susceptibility. We showed that this correction contains competing contributions from target–remote quantum geometry, remote-band dispersion, and relative remote–remote geometry. Consequently, the sign of the correction is not universal but depends on the detailed remote-band structure. These competing mechanisms were demonstrated numerically in the two-band Li–Wu and three-band Kapit–Mueller models. Interestingly, the spectrally flattened common-gap models, whose effective gaps are fixed solely by matching the leading weak-coupling correction, also reproduce the original GL coherence lengths reasonably well over a much wider coupling range.

We also examined the effects of introducing a finite bandwidth into the target band by modifying long-range hoppings. In this case, the full-band GL coherence length can exceed the quantum-geometric length even when the remote-band contribution continues to shorten the coherence length relative to the projected result. This distinction highlights the importance of separating genuine multiband corrections from changes caused by the finite target-band dispersion.

Our results clarify how the reliability of a band-projected geometric description of the GL coherence length depends on remote-band energies, dispersions, and interband geometry. In particular, the geometric length obtained from band projection is not a universal lower bound on the full multiband GL coherence length, and its applicability must be assessed in the context of the complete Cooper pairing susceptibility. The present conclusions are restricted to the normal-state Gaussian instability within the bare ladder approximation. Incorporating self-energy and vertex corrections, as well as fluctuations beyond Gaussian theory, remains an important direction for establishing the corresponding coherence lengths in interacting flat-band superconductors.

\begin{acknowledgments}
ChatGPT (GPT-6, OpenAI) is used for assistance of analytical and numerical calculations, and manuscript preparation. 
This study is supported by JSPS KAKENHI No.~26K06946.
\end{acknowledgments}

\appendix

\section{Orbital embedding and pairing-mode mixing}
\label{app:embedding}

The projected GL coherence length is obtained from the leading eigenvalue of an
orbital-resolved Cooper pair susceptibility, rather than from its expectation
value in a fixed pairing vector. This distinction is necessary when
comparing quantum metrics in different Bloch conventions. The relation
between the Cooper-pair mass, the minimal quantum metric, and orbital
embedding was established in Ref.~\cite{Huhtinen2022,Kalkan2026_2}, and related issues
for lattice observables and collective pairing responses were discussed
in Refs.~\cite{Simon2020,Tam2024}.
Here we specialize these established ideas to the static kernel
$\boldsymbol{M}(\boldsymbol q)$ used in Sec.~\ref{sec:analytic}, fixing the phase conventions and
specifying the symmetry conditions needed in the calculations for the Li--Wu (LW) and
Kapit--Mueller (KM) models.

\subsection{Cell and physical Fourier conventions}
\label{app:embedding_conventions}

Let $\boldsymbol R$ label the $N_c$ Bravais cells and
$\boldsymbol r_\alpha$ be the physical position of orbital $\alpha$
within a unit cell. We distinguish the two Fourier transformations
\begin{align}
 c^{\mathrm{cell}}_{\boldsymbol k\alpha\sigma}
 &=\frac{1}{\sqrt{N_c}}\sum_{\boldsymbol R}
 e^{-i\boldsymbol k\cdot\boldsymbol R}
 c_{\boldsymbol R\alpha\sigma},\nonumber\\
 c^{\mathrm{phys}}_{\boldsymbol k\alpha\sigma}
 &=\frac{1}{\sqrt{N_c}}\sum_{\boldsymbol R}
 e^{-i\boldsymbol k\cdot(\boldsymbol R+\boldsymbol r_\alpha)}
 c_{\boldsymbol R\alpha\sigma}.
 \label{app:embedding_electron}
\end{align}
If we introduce the diagonal matrix
$S_{\alpha\beta}(\boldsymbol k)
=\delta_{\alpha\beta}e^{-i\boldsymbol k\cdot\boldsymbol r_\alpha}$,
then $\boldsymbol c^{\rm phys}=S\boldsymbol c^{\rm cell}$ and
\begin{equation}
 P_{\mathrm{phys}}(\boldsymbol k)
 =S(\boldsymbol k)P_{\mathrm{cell}}(\boldsymbol k)
 S^\dagger(\boldsymbol k).
 \label{app:embedding_P}
\end{equation}
Note that this is a change of orbital Fourier convention, but not the
band-eigenvector gauge transformation
$|u_{\boldsymbol k}\rangle\mapsto e^{i\phi(\boldsymbol k)}
|u_{\boldsymbol k}\rangle$, which leaves $P$ invariant.

For the onsite pair $\hat\Delta_\alpha(\boldsymbol R)
=c_{\boldsymbol R\alpha\downarrow}
 c_{\boldsymbol R\alpha\uparrow}$, we define
\begin{align}
 \hat\Delta^\mathrm{cell}_\alpha(\boldsymbol q)
 &=\frac{1}{\sqrt{N_c}}\sum_{\boldsymbol R}
 e^{-i\boldsymbol q\cdot\boldsymbol R}
 \hat\Delta_\alpha(\boldsymbol R),\nonumber\\
 \hat\Delta^\mathrm{phys}_\alpha(\boldsymbol q)
 &=\frac{1}{\sqrt{N_c}}\sum_{\boldsymbol R}
 e^{-i\boldsymbol q\cdot(\boldsymbol R+\boldsymbol r_\alpha)}
 \hat\Delta_\alpha(\boldsymbol R).
 \label{app:embedding_pairs}
\end{align}
Writing $D(\boldsymbol q)=\mathrm{diag}_\alpha
[e^{-i\boldsymbol q\cdot\boldsymbol r_\alpha}]$ gives
$\boldsymbol\Delta^{\rm phys}=D\boldsymbol\Delta^{\rm cell}$.
For the static, noninteracting susceptibility
\begin{equation}
 \Pi^X_{\alpha\beta}(\boldsymbol q,T)
 =\int_0^{1/T}\!d\tau\,
 \langle T_\tau\hat\Delta^X_\alpha(\boldsymbol q,\tau)
 \hat\Delta^{X\dagger}_\beta(\boldsymbol q,0)\rangle_0,
 \label{app:embedding_Pi_def}
\end{equation}
with $X=\mathrm{cell},\mathrm{phys}$, it follows that
\begin{equation}
 \boldsymbol\Pi_{\rm phys}(\boldsymbol q,T)
 =D(\boldsymbol q)\boldsymbol\Pi_{\rm cell}(\boldsymbol q,T)
 D^\dagger(\boldsymbol q).
 \label{app:embedding_cov}
\end{equation}
In particular the full set of eigenvalues, the Thouless
criterion, and the curvature of the dominant eigenvalue are
identical in the two conventions, also for dispersive remote bands.
Note that both $S$ and $D$ are diagonal phase matrices, but the former uses
single-particle momentum $\boldsymbol k$ and the latter the
pair momentum $\boldsymbol q$.

As in the main text,
for an isolated rank-one projector, the projected kernel is
\begin{equation}
 M_{\alpha\beta}(\boldsymbol q)
 =\left\langle P_{\alpha\beta}(\boldsymbol k_+)
 P_{\beta\alpha}(\boldsymbol k_-)\right\rangle_{\rm BZ},
 \quad \boldsymbol k_\pm=\boldsymbol k\pm\boldsymbol q/2.
 \label{app:embedding_M}
\end{equation}
It obeys the same relation
$\boldsymbol{M}_{\rm phys}=D\boldsymbol{M}_{\rm cell}D^\dagger$. 
A physically embedded metric can alternatively be
calculated from $P_{\rm cell}$ by replacing the ordinary derivative
with a covariant derivative,
\begin{equation}
 \nabla_j P_{\rm cell}
 =\partial_j P_{\rm cell}-i[\hat{r}_j,P_{\rm cell}],\quad
 (\hat{r}_j)_{\alpha\beta}=r_{\alpha j}\delta_{\alpha\beta}.
 \label{app:embedding_derivative}
\end{equation}

\subsection{Eigenvalue curvature and minimal metric}
\label{app:embedding_mixing}

As in the main text,
we assume the uniform orbital-weight condition
$\langle P_{\alpha\alpha}\rangle_{\rm BZ}=1/N$.
Because $M_{\alpha\beta}(0)=\langle|P_{\alpha\beta}|^2\rangle$
and $P^2=P$, the normalized vector
$|e\rangle=N^{-1/2}(1,\ldots,1)^T$ is a leading eigenvector of
$\boldsymbol{M}_0=\boldsymbol{M}(0)$ with eigenvalue $m_0=1/N$. We assume this
eigenvalue is nondegenerate. Along one Cartesian direction $i$,
we write $\boldsymbol{M}(q\boldsymbol{e}_i)=\boldsymbol{M}_0+q\boldsymbol{M}_1+q^2\boldsymbol{M}_2+\cdots$ and
\begin{equation}
 m(q)=\frac1N[1-\ell_{\mathrm{proj},i}^2q^2+O(q^4)] .
 \label{app:embedding_length}
\end{equation}
For $g_{ij}(\boldsymbol k)=\tfrac12\mathrm{tr}
[(\partial_iP)(\partial_jP)]$, the uniform-vector matrix
element gives
\begin{equation}
 \langle e|\boldsymbol{M}(q)|e\rangle
 =\frac1N[1-\bar g_{ii}q^2+O(q^4)] .
 \label{app:embedding_fixed}
\end{equation}
However, nondegenerate eigenvalue perturbation theory gives
\begin{equation}
 \ell_{\mathrm{proj},i}^2=\bar g_{ii}
 -N\sum_{n\ne e}
 \frac{|\langle n|\boldsymbol{M}_1|e\rangle|^2}{m_0-m_n}.
 \label{app:embedding_correction}
\end{equation}
Here $\boldsymbol{M}_0|n\rangle=m_n|n\rangle$. The second term is
nonnegative and describes first-order pairing-mode mixing.
Thus $\ell_{\mathrm{proj},i}^2=\bar g_{ii}$ in a given convention
precisely when $\boldsymbol{M}_1|e\rangle=0$, for which the diagonal matrix element
$\langle e|\boldsymbol{M}_1|e\rangle=0$ already vanishes. 

For reference, the minimal-metric identity can be obtained in the
same notation as follows~\cite{Huhtinen2022}. Apply the diagonal
rephasing $P\mapsto e^{-ik_i \hat{z}}Pe^{ik_i \hat{z}}$ with
$\hat{z}=\mathrm{diag}(z_1,\ldots,z_N)\in \mathbb{R}^{N\times N}$, and define
\begin{equation}
 \boldsymbol{L}=m_0 1_N-\boldsymbol{M}_0,\qquad\boldsymbol{b}=i\sqrt N\,\boldsymbol{M}_1|e\rangle.
 \label{app:embedding_Lb}
\end{equation}
Here $\boldsymbol{L}$ is positive semidefinite, with the uniform vector as
its only zero mode, and $\boldsymbol{b}$ is real and orthogonal to $|e\rangle$.
The first-order mixing vector and the metric transform as
\begin{align}
 \boldsymbol{b}_{\boldsymbol{z}}&=\boldsymbol{b}+\boldsymbol{L}\boldsymbol{z},\nonumber\\
 \bar g_{ii}(\boldsymbol{z})&=\bar g_{ii}(0)
 +\boldsymbol{b}^{\mathsf T}\boldsymbol{z} +\boldsymbol{z}^{\mathsf T}\boldsymbol{b}
+\boldsymbol{z}^{\mathsf T}\boldsymbol{L}\boldsymbol{z},
 \label{app:embedding_quad}
\end{align}
where $\boldsymbol{z}=(z_1,\ldots,z_N)^{\mathsf T}\in \mathbb{R}^N$. The scalar shift of all $z_\alpha\mapsto z_\alpha+z_0$
is irrelevant. Completing the square, with the Moore--Penrose
inverse $\boldsymbol{L}^+$, therefore yields
\begin{equation}
 \ell_{\mathrm{proj},i}^2
 =\bar g_{ii}(0)-\boldsymbol{b}^{\mathsf T}\boldsymbol{L}^+\boldsymbol{b}
 =\min_{\boldsymbol{z}}\bar g_{ii}(\boldsymbol{z}).
 \label{app:embedding_min}
\end{equation}
At the minimum, $\boldsymbol{b}_{\boldsymbol{z}}=0$, and the minimized convention has no
first-order mixing. 
The physical embedding
need not itself minimize the metric, and symmetry is an important additional
condition for vanishing mixing. 

\subsection{Symmetry selection in the LW and KM models}
\label{app:embedding_symmetry}

An onsite-pair point-group symmetry constrains the first derivative.
If $\boldsymbol{M}(R_g\boldsymbol q)=V_g\boldsymbol{M}(\boldsymbol q)V_g^\dagger$ with a
momentum-independent representation $V_g$ on the pair components,
then $\{\partial_{q_i}\boldsymbol{M}|_0\}=(\boldsymbol{M}_x,\boldsymbol{M}_y)$ transforms as a spatial vector.
For a nontrivial planar rotation and $V_g\propto 1_N$, the two
first derivatives vanish. In general, a scalar leading mode
can mix with vector-like internal pairing modes; rotational
symmetry alone does not forbid it. 
In addition to rotation symmetry, the first-order mixing can be forbidden due to translation symmetry.
The derivation of Eq.~\eqref{eq:beta_general} requires not only the absence of first-order mixing in \(\boldsymbol M(\boldsymbol q)\), but also that the uniform pairing vector be an eigenvector of \(\boldsymbol B(0)\). Since both \(\boldsymbol M\) and \(\boldsymbol B\) arise from the same Cooper pair susceptibility, they obey the corresponding spatial symmetry constraints. 
We examine these two conditions for the models studied in Sec.~\ref{sec:applications}.

\emph{Li--Wu honeycomb-lattice model.} A site-centered $C_3$ rotation
preserves each of the two sublattice labels, up to Bravais
translations. With the physical orbital positions in the Fourier
phases, both local onsite-pair components transform trivially, and therefore
the corresponding $V_{C_3}$ is the identity, $V_{C_3}=1_2$. Hence
$M^{\rm phys}_1|e\rangle=0$ in both planar directions, and
$\ell_{\mathrm{proj},i}^2=\bar g_{ii}^{\rm phys}$.
Furthermore, the two diagonal elements of \(\boldsymbol B(0)\) are equal for the symmetry-equivalent sublattices, while \(\boldsymbol B(0)\) is real symmetric in the time-reversal-related Cooper pair channel at zero pair momentum. Consequently, the uniform vector is also an eigenvector of \(\boldsymbol B(0)\), satisfying the second condition required for Eq.~\eqref{eq:beta_general}.

\emph{Kapit--Mueller square-lattice model.} The magnetic phases of
the two time-reversed spins cancel in the local onsite pair, so
its susceptibility has the underlying one-site translation symmetry.
In the three-orbital magnetic-cell description, the uniform pair
sector is distinct from the other folded-momentum sectors and
translation symmetry prevents mixing between them. 
In the
physical convention it follows, for the ideal model, that
$\boldsymbol{M}_{\rm phys}(\boldsymbol q)|e\rangle=m_e(\boldsymbol q)|e\rangle$
near $\boldsymbol q=0$ (indeed throughout the sector without a
band crossing). Thus again
$\ell_{\mathrm{proj},i}^2=\bar g_{ii}^{\rm phys}$.
The same translation symmetry also constrains the regular kernel \(\boldsymbol B(0)\). Since the uniform pairing vector belongs to the trivial translation sector, it cannot mix with the other folded-momentum sectors, and hence \(\boldsymbol B(0)|e\rangle=b_0|e\rangle\). Thus both symmetry conditions required for Eq.~\eqref{eq:beta_general} are satisfied.
Although the
KM model also has $C_4$ symmetry, a rotation-based argument would
require its explicit action, including magnetic phases, on
the three-component pair field. 
On the other hand, the translation selection rule is more direct here.

\bibliography{flatband_references}

\end{document}